\documentclass[pdflatex,sn-nature]{sn-jnl}%

\usepackage{graphicx}%
\usepackage{multirow}%
\usepackage{amsmath,amssymb,amsfonts}%
\usepackage{amsthm}%
\usepackage{mathrsfs}%
\usepackage[title]{appendix}%
\usepackage{xcolor}%
\usepackage{textcomp}%
\usepackage{manyfoot}%
\usepackage{booktabs}%
\usepackage{dsfont}

\begin{document}

\title[genZ]{Snapshot 3D Fluorescence Microscopy by PSF Engineering}

\author[1]{\fnm{Danielle} \sur{Sapir}}
\author[2]{\fnm{Ori Refael} \sur{Cohen}}
\author[3]{\fnm{Leen} \sur{Ileimi}}
\author[3]{\fnm{Noam} \sur{Zoref}}
\author[3]{\fnm{Onit} \sur{Alalouf}}
\author[1,3,*]{\fnm{Yoav} \sur{Shechtman}}

\affil[1]{\orgdiv{Faculty of Electrical \& Computer Engineering}, \orgname{Technion - Israel Institute of Technology}, \orgaddress{\city{Haifa}, \state{Israel}}}
\affil[2]{\orgdiv{Russell Berrie Nanotechnology Institute}, \orgname{Technion - Israel Institute of Technology}, \orgaddress{\city{Haifa}, \state{Israel}}}
\affil[3]{\orgdiv{Faculty of Biomedical Engineering}, \orgname{Technion - Israel Institute of Technology}, \orgaddress{\city{Haifa}, \state{Israel}}}
\affil[*]{\orgname{\href{mailto:yoavsh@technion.ac.il}{yoavsh@technion.ac.il}}}

\abstract{Three-dimensional fluorescence microscopy trades acquisition speed and phototoxicity against axial coverage, which limits volumetric imaging of live, dynamic samples. We present genZ, a snapshot 3D microscopy framework that combines point-spread-function (PSF) engineering, with a deep learning network that reconstructs a 16-plane z-stack from one or two 2D frames in a single forward pass. genZ is trained on the largest paired experimental dataset to date of PSF-encoded and conventionally scanned z-stacks, which we provide here, and learns the acquisition plane of the system jointly with the network (zSelect). A physics-informed consistency constraint of repropagating through a model of the experimental PSF improves single-frame reconstruction from the PSF-encoded channel, and a dual-channel configuration, which acquires a standard and a PSF-encoded frame simultaneously, preserves near-focus detail while sustaining reconstruction farther from focus, enabling volumetric reconstruction of a live-cell time-lapse without z-scanning. Using a differentiable forward model, we also learn the phase mask end-to-end: masks learned for mitochondria, microtubules or both converge in simulation to one family of compact, depth-encoding PSFs that reconstruct better than a classical Tetrapod mask and generalize across structures. The method is also demonstrated to work on a second microscope via retraining, showing that genZ offers an accessible, scalable route to snapshot 3D imaging of live cells.}


\maketitle

Three-dimensional fluorescence microscopy is essential for resolving the full structure of biological specimens, but it is fundamentally throughput-limited: acquiring a full z-stack conventionally requires mechanically scanning the objective or sample through many axial planes, trading acquisition speed, photobleaching, and phototoxicity against axial coverage and resolution. This trade-off holds for all fluorescence microscopy configurations ranging from confocal \cite{jonkman2015confocal, pawley2006handbook} through light-sheet \cite{huisken2004spim, power2017guide} to wide-field \cite{fischer2011microscopy, sibarita2005deconvolution}, and is most acute for live, dynamic specimens, where biological processes can unfold on a timescale comparable to the scan itself. Recovering a volume from a snapshot would overcome this temporal resolution limitation, but would require compressing three-dimensional information into a limited number of measurements.

Existing optical strategies address this challenge through different compromises~\cite{mertz2019strategies}. Fast focal sweeping, including approaches based on tunable acoustic gradient lenses, accelerates acquisition but requires additional hardware and retains sequential sampling. Multifocus systems capture several planes simultaneously, spreading different axial sample planes laterally on the detector, requiring highly specialized optical components \cite{abrahamsson2013multifocus, xiao2020zsplitter}. Other approaches excite several planes in rapid succession, as in reverberation two-photon microscopy \cite{beaulieu2020reverberation}, or recover volumes computationally by space-variant deconvolution \cite{czuchnowski20253d}. Light-field microscopy records spatial and angular information through a microlens array, allowing snapshot volumetric reconstruction while trading spatial resolution \cite{levoy2006lightfield,prevedel2014whole,wang2021vcdnet,yi2023fvcd}. Extended-depth-of-field (EDOF) optics produce an extended-focus image which sums, rather than separates, information from different axial planes \cite{mertz2019strategies}.

Using deep learning for reconstruction provides a complementary way to resolve this ambiguity. Deep-Z and its successors infer fluorescence plane refocusing from conventional images by learning relationships between the input image and the three-dimensional structure represented in paired training data \cite{wu2019deepz,huang2021recurrentmz}. Diffusion models have also been used to classify 3D cell shapes from single 2D microscopy images \cite{waibel2023dispr}. Learned reconstruction also improves light-field imaging \cite{wang2021vcdnet,yi2023fvcd}. In these implementations, the optical decoding is designed separately from the imaging system, i.e.\ the reconstruction network is trained to recover a volume from an image captured by a given optical system.

Phase masks and diffusers can engineer depth-dependent point spread functions (PSFs) that encode volumetric information into a single camera image \cite{antipa2018diffusercam,yanny2020miniscope3d}. Although widely established in single-molecule localization microscopy (SMLM), the application of PSF engineering to general fluorescence microscopy remains relatively unexplored. These systems record only the encoded image and recover the volume by inverting a calibrated PSF model under hand-imposed sparsity priors, which suits sparse scenes but becomes ill-conditioned at higher fluorescence densities. Depth encoding has therefore not been combined with structural priors learned from real paired data, and it remains open whether a standard image, an encoded image, or both together best constrains the volume in dense specimens. Importantly, phase-mask-based PSF engineering offers the potential for a uniquely simple implementation of snapshot 3D fluorescence imaging by inserting a phase mask, which is becoming increasingly simple to fabricate based on 3D printing \cite{orangekedem2023nearindex,orangekedem2025lowres,leites2026dlp}, into the emission path of a standard microscope \cite{goldenberg2026deeplocalization,cohen2026plugandplay}.

Furthermore, phase masks can be algorithmically optimized jointly with the decoding network; however, these approaches have so far primarily targeted sparse emitter localization, extended-depth-of-field 2D projections, or have been evaluated only in simulation \cite{sitzmann2018endtoend,metzler2020deepoptics,chang2019deepoptics,haputhanthri2022differentiable,nehme2020deepstorm3d,nehme2020psfpair,goldenberg2022multicolor,atalayappak2026mantis,jin2020deepdof,deb2022fouriernets}. Conversely, although training directly on real paired experimental data demonstrably improves performance over simulation, existing methods using real snapshots have relied on fixed, classically designed phase masks to predict binary occupancy grids \cite{opatovski2024depthenhanced}. Dense, continuous-intensity 3D reconstruction under real acquisition conditions requires paired experimental data at a scale that, to our knowledge, has not been available so far.

Here, we present genZ, a framework for reconstructing dense fluorescence microscopy volumes from one or two snapshot channels. A phase mask in the detection path provides depth encoding, and a deterministic, multi-scale transformer predicts the corresponding z-stack in one forward pass; a single GPU (NVIDIA A100) reconstructs up to 65 volumes per second (Supplementary Table~19). The framework can receive a standard image, a PSF-encoded image or both, and also learns the optimal acquisition plane jointly with the reconstructor, once for each imaging system and sample type. We demonstrate genZ on two microscopes and on specimen sizes ranging from the subcellular to the multicellular scale.

A major contribution of this work is, to our knowledge, the largest dataset to date of paired fluorescence z-stacks acquired with both a standard and an engineered PSF (Supplementary Table~1): thousands of registered standard and PSF-encoded z-stacks with calibration-bead measurements, collected across specimens and imaging sessions by an automated acquisition and preprocessing pipeline. Unlike prior learned-optics fluorescence systems that rely heavily on simulated validation \cite{deb2022fouriernets}, these measurements expose the reconstruction model to the noise, aberrations and alignment variations of the experimental system, and provide a resource for evaluating future reconstruction methods on real data.

Finally, we learn optimal phase masks jointly with the network in simulation, and explore how the preferred encoding depends on specimen structure and how well it transfers between structures.

\section{Results}\label{sec2}

\subsection{Approach overview: learning snapshot volumetric reconstruction from paired experimental data}\label{subsec:platform}
\begin{figure}[!htbp]
\centering
\includegraphics[width=\linewidth]{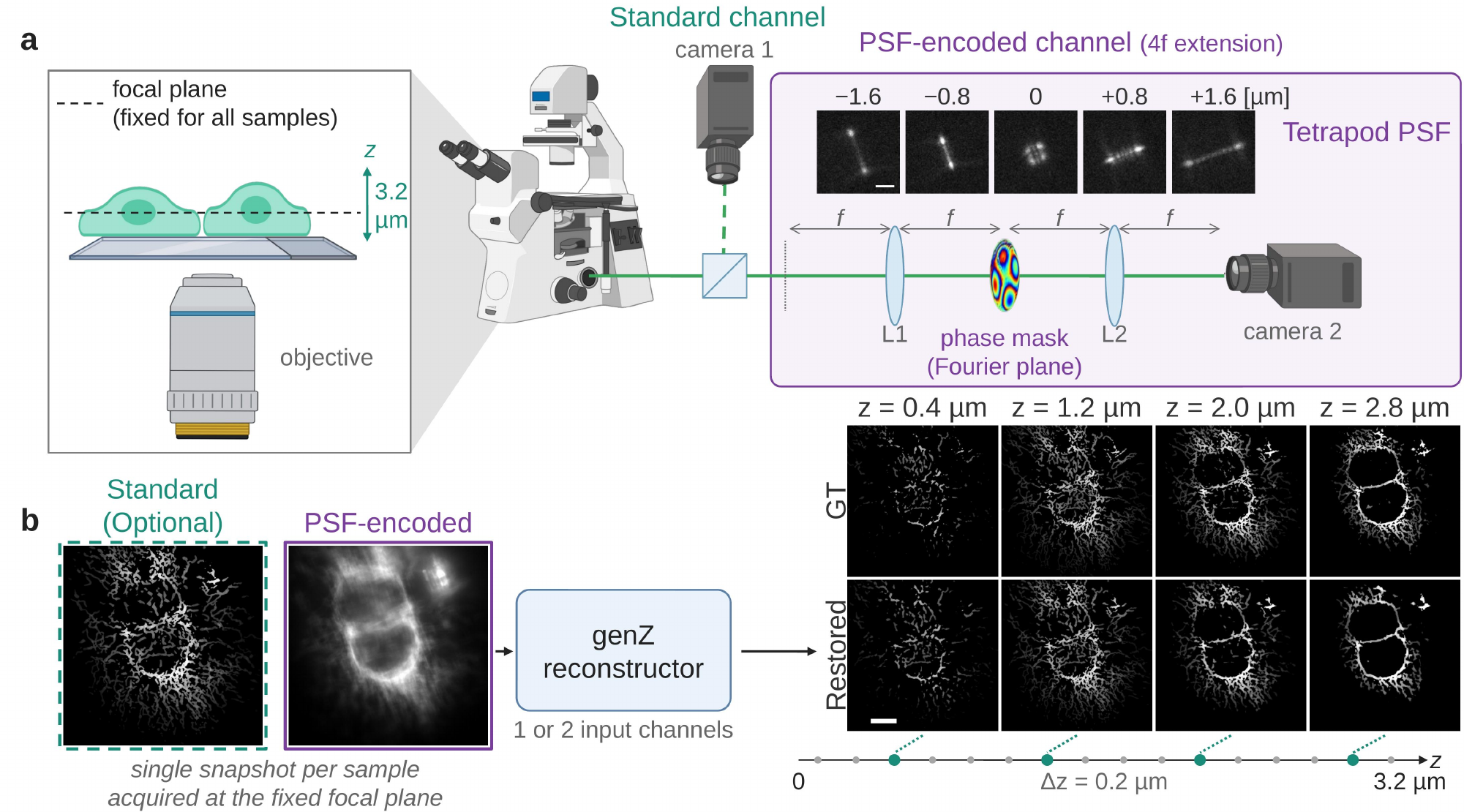}%
\caption{\textbf{Method overview.} \textbf{a}, Optical arrangement for paired training data and snapshot imaging. A standard camera path is combined with a PSF-encoded path containing a phase mask in the Fourier plane of a 4\(f\) relay; the experimentally measured Tetrapod bead PSF is shown at \(z=-1.6\), \(-0.8\), \(0\), \(+0.8\) and \(+1.6\,\mu\)m (left to right; scale bar: \(2\,\mu\)m). Full stacks are acquired only for training; at usage, only 2D snapshots are acquired, at the learned focal plane. \textbf{b}, Experimental snapshot 3D reconstruction of a held-out mitochondria field of view (measured data, not simulation) using the Dual model (\S\ref{subsec:channels}). The standard input and the PSF-encoded input are acquired at the same focal plane. Four planes from the 16-plane reference and reconstructed stacks are displayed. The reference is the masked ground truth (GT) defined in Methods (\S\ref{subsec:preprocessing}). Scale bar: \(12\,\mu\)m.}
\label{fig:overview}
\end{figure}

genZ reconstructs a fluorescence z-stack, at \(dz\) increments smaller than the depth-of-field of the objective, from one or two 2D snapshot frames (guidance frames). The paired data comes from two imaging paths on a conventional inverted fluorescence microscope: a standard path and a path with a phase mask in the Fourier plane of a 4\(f\) relay (Fig.~\ref{fig:overview}a). Guidance frames can come from the standard (ST) channel, from the PSF-encoded channel, or from both at the same focal plane (Dual configuration), which a beam splitter allows to acquire simultaneously. During training, registered z-stacks through both paths provide the volumetric targets and the candidate guidance frames, from which the axial-plane selection module, zSelect, learns the acquisition plane for a specified setup and specimen type; acquisition-plane selection is therefore automated rather than chosen manually for each specimen (Methods, \S\ref{subsec:zselect}). After training, this plane is fixed and the network reconstructs the volume from the snapshot alone, without a reference stack (usage procedure in Methods, \S\ref{subsec:usage}).

For the cellular datasets, our ground truth (GT) target is a 16-plane window (\(3.2\,\mu\)m at \(0.2\,\mu\)m intervals, using a \(100\times\) objective) of the 32-plane acquired stack, placed at each stack's sharpest plane, with additional out-of-focus background rejection (Methods, \S\ref{subsec:preprocessing}). Heights are measured from the plane at which the lowest cells on the coverslip come into focus, denoted as ``height from the glass'' (Methods, \S\ref{subsec:usage}). With additional datasets, we test reconstruction of up to 48-slice z-stacks (\(6\,\mu\)m steps over \(282\,\mu\)m, using a \(10\times\) objective; Methods, \S\ref{subsec:dataset}).

The reconstruction network is a hierarchical, multi-scale transformer derived from the Hourglass Diffusion Transformer architecture \cite{crowson2024hourglass}, trained as a deterministic regressor that maps the input image or image pair to a volumetric intensity stack in one forward pass (Fig.~\ref{fig:overview}b). The architecture, the differentiable plane selection and the training details are described in Methods (\S\ref{subsec:zselect}--\ref{subsec:restoration}).

\subsection{Experimental snapshot 3D -- standard and encoded snapshots provide complementary information}\label{subsec:main-results}

We first asked how much volumetric information a standard snapshot contains and whether a depth-encoding mask improves reconstruction. We used the Tetrapod (TP) mask, a depth-encoding phase mask designed for three-dimensional SMLM~\cite{shechtman2014optimal}, and compared genZ models trained with either one standard frame (1\(\times\)ST) or one Tetrapod-encoded frame (1\(\times\)TP). The TP model is trained with a convolution-domain consistency regularizer that keeps the reconstructed volume consistent with the measured encoded stack: it numerically propagates the prediction through the calibrated forward model and compares the result with the experimental TP measurements (1\(\times\)TP + conv-reg; Methods, \S\ref{subsec:convreg}). Both models predict the same GT target (\S\ref{subsec:platform}).

\begin{figure}[!htbp]
\centering
\makebox[\linewidth][c]{\includegraphics[width=18cm]{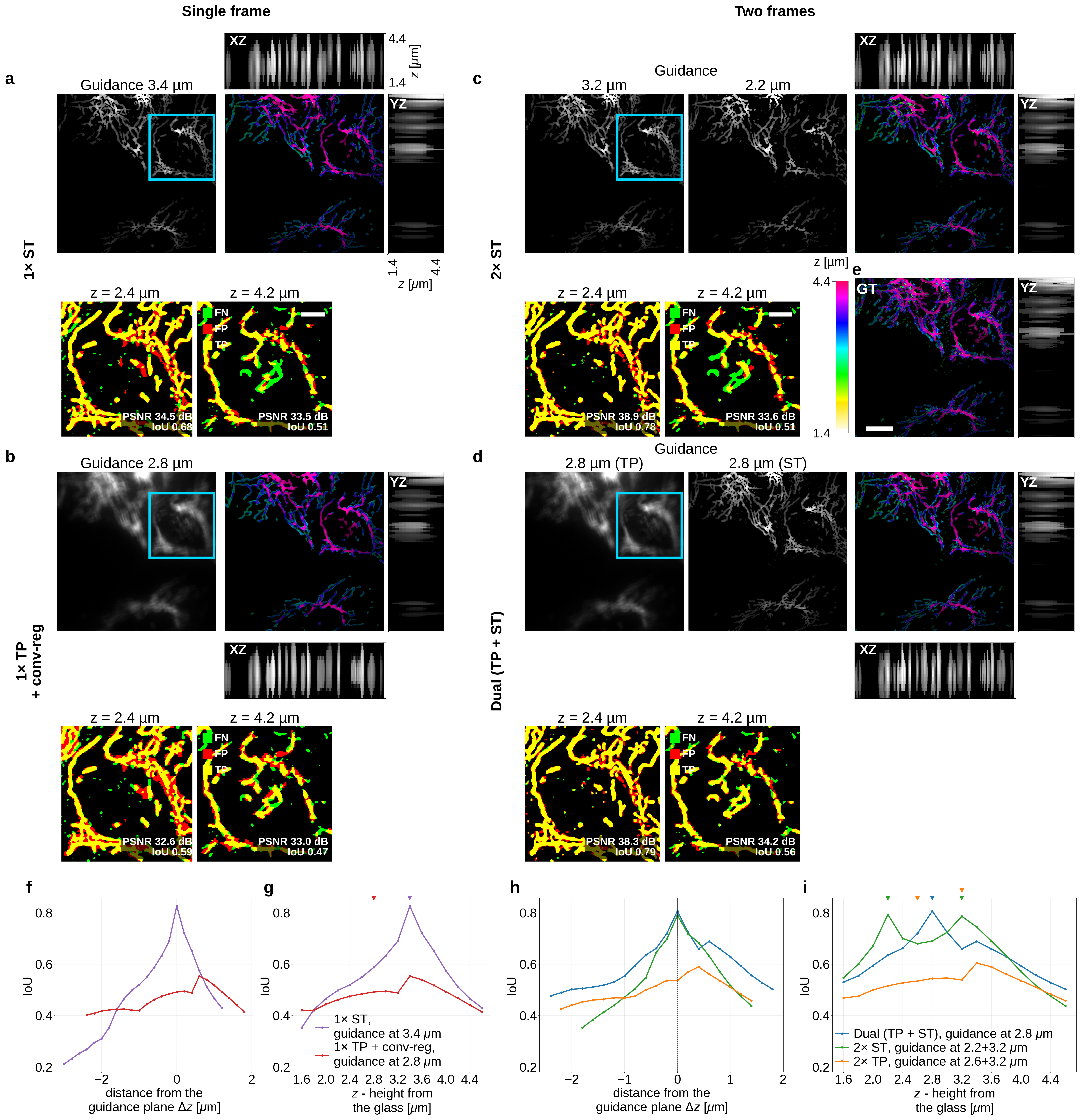}}%
\caption{\textbf{Experimental reconstructions from single and paired frames.} One held-out mitochondria field of view, reconstructed from \textbf{a}, one standard (ST) frame; \textbf{b}, one TP frame (1\(\times\)TP + conv-reg); \textbf{c}, two ST frames (2\(\times\)ST); and \textbf{d}, one TP and one ST frame acquired simultaneously at the same plane (Dual). Each panel shows the guidance frame(s) at the zSelect planes and the reconstructed z-stack, color-coded by height, with XZ and YZ views (XZ view below the reconstruction in \textbf{b},\textbf{d}); below them, overlays of the binarized reconstruction and GT at \(z=2.4\) and \(4.2\,\mu\)m within the region framed in cyan on the guidance frame (yellow: true positive; red: false positive; green: false negative; whole-slice PSNR and IoU inset; scale bar: \(5\,\mu\)m). \textbf{e}, GT z-stack, color-coded by height, with YZ view (scale bar: \(12\,\mu\)m). \textbf{f}--\textbf{i}, IoU over the mitochondria test set (502 z-stacks) for the single-frame (\textbf{f},\textbf{g}) and two-frame (\textbf{h},\textbf{i}) configurations versus \textbf{f},\textbf{h}, the signed distance \(\Delta z\) to the nearest guidance plane and \textbf{g},\textbf{i}, the height \(z\) from the glass (\(1.6\)--\(4.6\,\mu\)m, value at each plane calculated from \(\geq\!\sim\!240\) stacks; \(z=0\) where the lowest cells come into focus, Methods, \S\ref{subsec:usage}); triangles mark the guidance planes. 2\(\times\)TP (orange in \textbf{h},\textbf{i}): Supplementary Fig.~3; unregularized 1\(\times\)TP: Supplementary Fig.~9; PSNR versions: Supplementary Fig.~2.}
\label{fig:results_exp}
\end{figure}

Figure~\ref{fig:results_exp}a,b,e shows representative single-frame reconstructions from the 502 held-out mitochondria z-stacks. In the enlarged region, both single-frame models reconstruct the outer loop, but the ring-shaped mitochondrion inside it is largely missed by the ST reconstruction and recovered by the TP reconstruction. Over the full test set, the ST model was more accurate on average (\(34.7\)\,dB PSNR and IoU \(0.557\), against \(33.0\)\,dB and \(0.476\) for the TP model; Supplementary Table~5). Its advantage was concentrated near the acquisition plane, where it reached the highest reconstruction accuracy (\(41.6\)\,dB and IoU \(0.827\) at \(\Delta z=0\), against \(32.8\)\,dB and \(0.492\)). This identifies an important limitation of applying a PSF optimized for SMLM \cite{shechtman2014optimal} to dense structures: the Tetrapod PSF has a large footprint, compromising lateral resolution when used for imaging continuous structures, whereas the ST image resolves features near its focal plane very well.
Figure~\ref{fig:results_exp}f,g shows how this comparison depends on depth, both versus the distance from the acquisition plane and versus the height from the glass. Away from its plane, the ST reconstruction deteriorated steeply, while the TP reconstruction was more uniform across depth and matched or exceeded ST at the edges of the evaluated range. Thus, the benefit of depth encoding is not captured by the z-averaged score alone: it changes where useful information is available within the reconstructed volume. The model trained without the consistency regularizer and the guidance-plane controls are compared in Supplementary Note~2 (Supplementary Table~6 and Figs.~8--9).

\subsection{Combining a standard and an encoded channel extends reconstruction depth}\label{subsec:channels}

We next examined whether two frames, and in particular a standard frame combined with an encoded frame, extend reconstruction depth. We compared two standard frames at different focal planes (2\(\times\)ST), two Tetrapod frames at different planes (2\(\times\)TP), and one ST and one TP frame at the same focal plane (Dual). The 2-image configurations have the same acquisition cost: they use the same two-camera beam-splitter and 4\(f\) arrangement, detector area, illumination, exposure time and photon budget. Each can be acquired in one exposure. zSelect determines the focal position or positions for each model; the selected values are shown in Fig.~\ref{fig:results_exp}g,i. Representative reconstructions appear in Fig.~\ref{fig:results_exp}c--e.

Reconstruction from two standard views achieved similar mean quality as the Dual configuration, with 2\(\times\)ST slightly higher overall (IoU \(0.642\) versus \(0.628\); Supplementary Table~5). The depth profiles explain the different strengths behind these averages: the 2\(\times\)ST reconstruction was strongest where its acquisition planes bracketed the structures of interest, but declined outside them, whereas the Dual configuration is superior when the structures of interest are not contained within the 2\(\times\)ST brackets. All configurations that include an ST frame reach IoU \(0.79\)--\(0.83\) at their guidance planes (Supplementary Table~5). The 2\(\times\)TP configuration was less accurate than Dual and is shown in Supplementary Fig.~3.

Importantly, the Dual approach retained the focal detail provided by its standard image while degrading more slowly with distance from that plane (Fig.~\ref{fig:results_exp}h,i). Relative to 1\(\times\)ST, its gain reached \(0.19\) IoU at \(2\,\mu\)m below the acquisition plane, illustrating the additional information contributed by the encoded channel.

\begin{figure}[p]
\centering
\makebox[\textwidth][c]{\includegraphics[width=18cm]{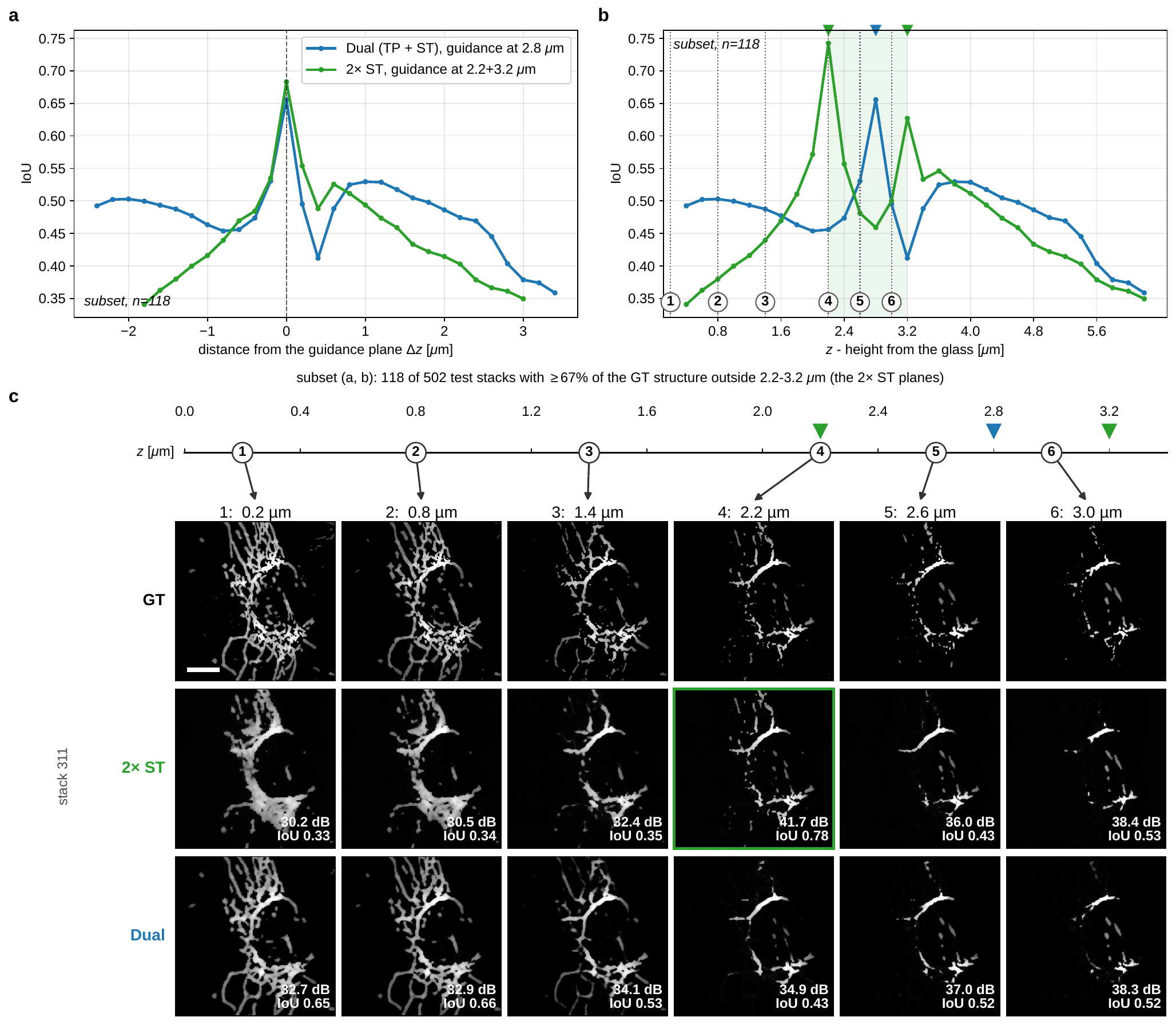}}%
\caption{\textbf{Dual and 2\(\times\)ST reconstructions away from the 2\(\times\)ST planes.} \textbf{a},\textbf{b}, IoU of Dual and 2\(\times\)ST on the subset of 118 mitochondria test stacks with at least two thirds of the GT structure outside \(2.2\)--\(3.2\,\mu\)m, the span of the 2\(\times\)ST planes, \textbf{a}, versus the signed distance \(\Delta z\) to the nearest guidance plane (for 2\(\times\)ST, the nearer of its two planes) and \textbf{b}, versus the height \(z\) from the glass over the full height range; triangles mark the guidance planes, the shaded band in \textbf{b} marks the 2\(\times\)ST span and the circled numbers the heights shown in \textbf{c}. \textbf{c}, One stack of the subset (stack 311): GT, 2\(\times\)ST and Dual reconstructions at the six heights marked in \textbf{b}, shown as a crop centered on the cell (\(440\times440\) of \(640\times640\) pixels), with PSNR and IoU of the whole slice; the green frame marks a 2\(\times\)ST guidance plane. Scale bar: \(10\,\mu\)m.}
\label{fig:results_subset}
\end{figure}

This behavior is strongly noticeable when observing the 118 test stacks containing the most structure outside the span of the 2\(\times\)ST planes (Fig.~\ref{fig:results_subset}): Dual reached significantly higher IoU than 2\(\times\)ST below about \(1.6\,\mu\)m and above about \(3.8\,\mu\)m, with the largest differences farthest from the 2\(\times\)ST planes, while 2\(\times\)ST was ahead between these heights, around its own planes (Fig.~\ref{fig:results_subset}a,b). Figure~\ref{fig:results_subset}c shows one stack of this subset: far from the 2\(\times\)ST planes, the Dual model restored structures that the 2\(\times\)ST reconstruction largely missed.

The physical-consistency regularizer was not needed in the two-channel cases, suggesting that the complementary measurements already constrain the ambiguity addressed by it (Supplementary Table~6 and Figs.~8--9). Full comparisons at matched distances and absolute heights are given in Supplementary Fig.~4.

Overall, these results demonstrate experimental snapshot 3D imaging by genZ, using two guidance frames in a single exposure. For these cellular datasets, Dual is the best configuration for restoring thicker samples, and 2\(\times\)ST is best where the structure of interest resides in a defined \(z\)-range, bracketed by the two guidance frames. Using genZ's output, the user might also interpolate the result into any focal plane, to get a continuous 3D structure; a held-out-plane test, with the same interpolation applied to the GT, is in Supplementary Note~5.

\subsection{Video-rate volumetric reconstruction of live cells}\label{subsec:video}

One of the greatest advantages of snapshot 3D microscopy is the enabling of the observation of living, dynamic, volumetric samples. Thus, we next applied the Dual model to restore the 3D structure of a live-cell time-lapse acquisition. We reconstructed a full volume from every frame of a two-channel time-lapse of live mitochondria acquired at 3 frames per second (fps). The acquisition rate of 3\,fps was determined by the tradeoff between the rapid photobleaching of the fluorescent dye (limiting the number of exposures), and the time required to capture the samples' motion dynamics (requiring a long enough video). This tradeoff is a strong motivation for using genZ for snapshot imaging in dynamic samples: when photobleaching is so high, acquiring a z-stack at every time point is unfeasible with our samples, whereas with genZ we can capture a single-plane 2D time-lapse and restore the full structure. Inference was performed offline and requires only a single forward pass through the deterministic transformer per time frame.

\begin{figure}[!htbp]
\centering
\includegraphics[width=\linewidth]{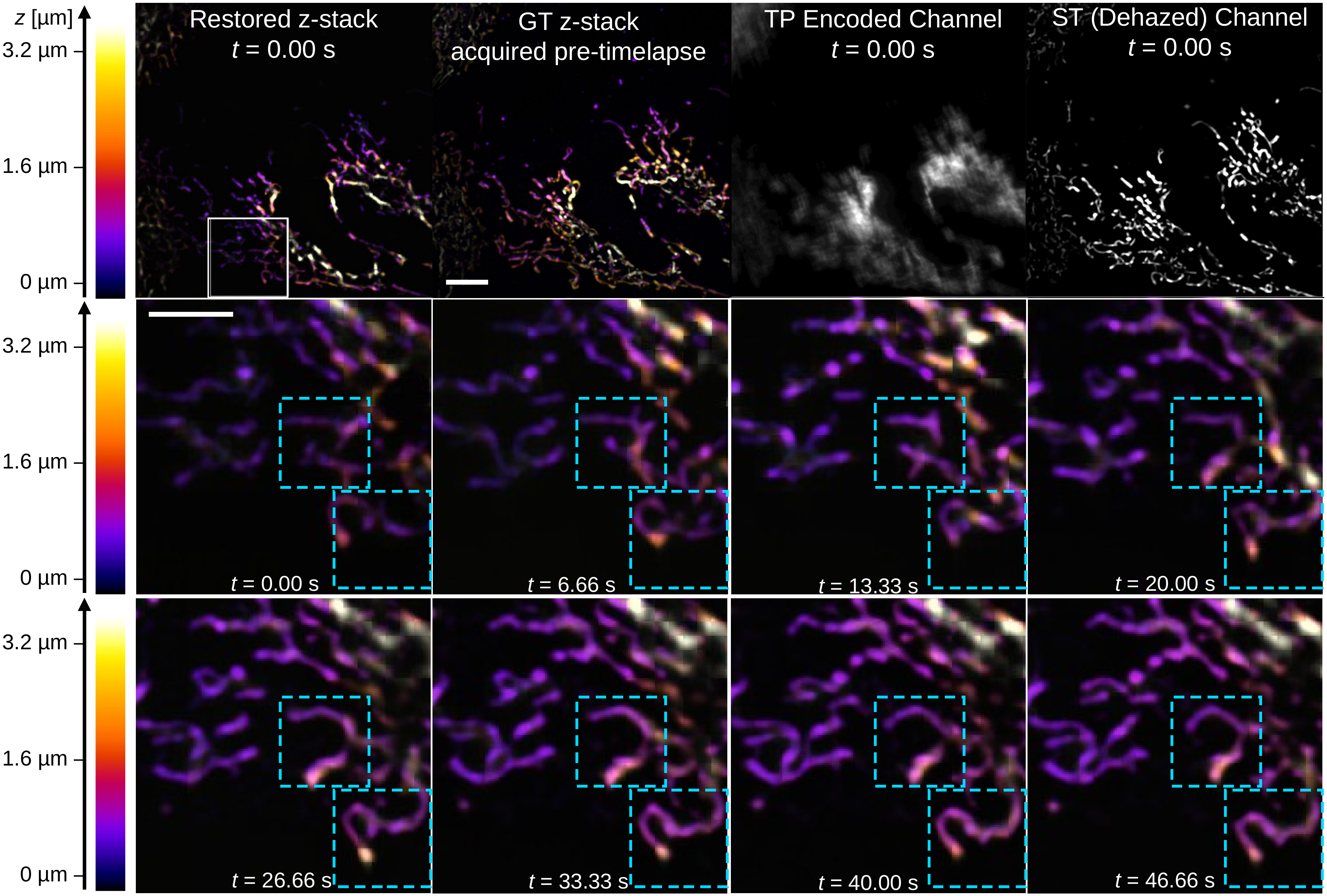}%
\caption{\textbf{Volumetric reconstruction of a live-cell time-lapse.} Live U2OS mitochondria labelled with MitoTracker Deep Red, imaged in the Dual configuration (one TP-encoded and one standard frame per time point) at 3 frames per second, and reconstructed frame by frame by the Dual model (one field of view, one time-lapse; Supplementary Videos~1 and 2). Top row: the reconstruction at \(t=0\)\,s; a reference z-stack of the same field acquired before the time-lapse, for qualitative comparison only; and the two input frames at \(t=0\)\,s (TP-encoded channel and dehazed ST channel). Lower rows: the region boxed in the top-left panel, reconstructed at eight time points \(6.66\)\,s apart; the dashed cyan squares, at the same position in every time point, mark two regions whose mitochondria change shape noticeably over the time-lapse. Volumes are color-coded by height within the 16-plane, \(3.2\,\mu\)m reconstruction window, which is specimen-centered (Methods, \S\ref{subsec:preprocessing}). Scale bars: \(10\,\mu\)m (top row) and \(5\,\mu\)m (time points).}
\label{fig:video}
\end{figure}

Interestingly, even with no temporal-motion prior such as smoothness, the model reconstructs smooth volumetric dynamics over time from a stream of 2D snapshots (Fig.~\ref{fig:video}). This strongly strengthens our confidence in the reconstruction, as dynamic ground truth data is unavailable here.

This application generates a volumetric time-series of moving specimens without axial scanning, removing the inter-plane delay and the associated motion artifacts of a scanned z-stack. A reference z-stack acquired before the time-lapse permits qualitative comparison of volumetric morphology (Fig.~\ref{fig:video}, top row). This experiment also tests generalization to live-cell data: the mitochondria used for training were fixed and labeled with a different fluorescent probe, and the live mitochondrial network differs in morphology from the fixed training specimens (fixed-specimen characterization in Supplementary Fig.~5).

\subsection{genZ is applicable across scales and microscopes}\label{subsec:spheroids}
To test the extendibility of the framework to different imaging systems and specimen scales, we applied genZ to multicellular Spheroids acquired on an IncuCyte S3 microscope with a \(10\times\)/0.3\,NA objective (effective magnification \(5\times\)) and its own Tetrapod mask (Methods, \S\ref{subsec:dataset})~\cite{opatovski2024depthenhanced}. We used the same reconstruction approach and training procedure, adapted to the spheroid stack dimensions. The dataset contains 592 training and 20 held-out spheroid stacks, sampled at \(6\,\mu\)m steps across \(282\,\mu\)m (Methods, \S\ref{subsec:dataset}), a substantially larger axial scale than the subcellular imaging experiments.

From a single experimental TP frame, the model trained with convolution-domain consistency recovered the spheroid shell and nuclei across multiple heights, reaching a mean PSNR of \(30.6\)\,dB on the 20 held-out spheroids (Fig.~\ref{fig:spheroids_compare}; more examples in Supplementary Fig.~29). Where the restored and GT stacks both contain structure, the restored height differed from the GT height by a median of \(12\,\mu\)m, two planes, for the spheroid in Fig.~\ref{fig:spheroids_compare}, with the largest differences on the steep rim of the shell. This result showcases the versatility of genZ across microscopes and specimen types.

\begin{figure}[!htbp]
\centering
\includegraphics[width=\textwidth]{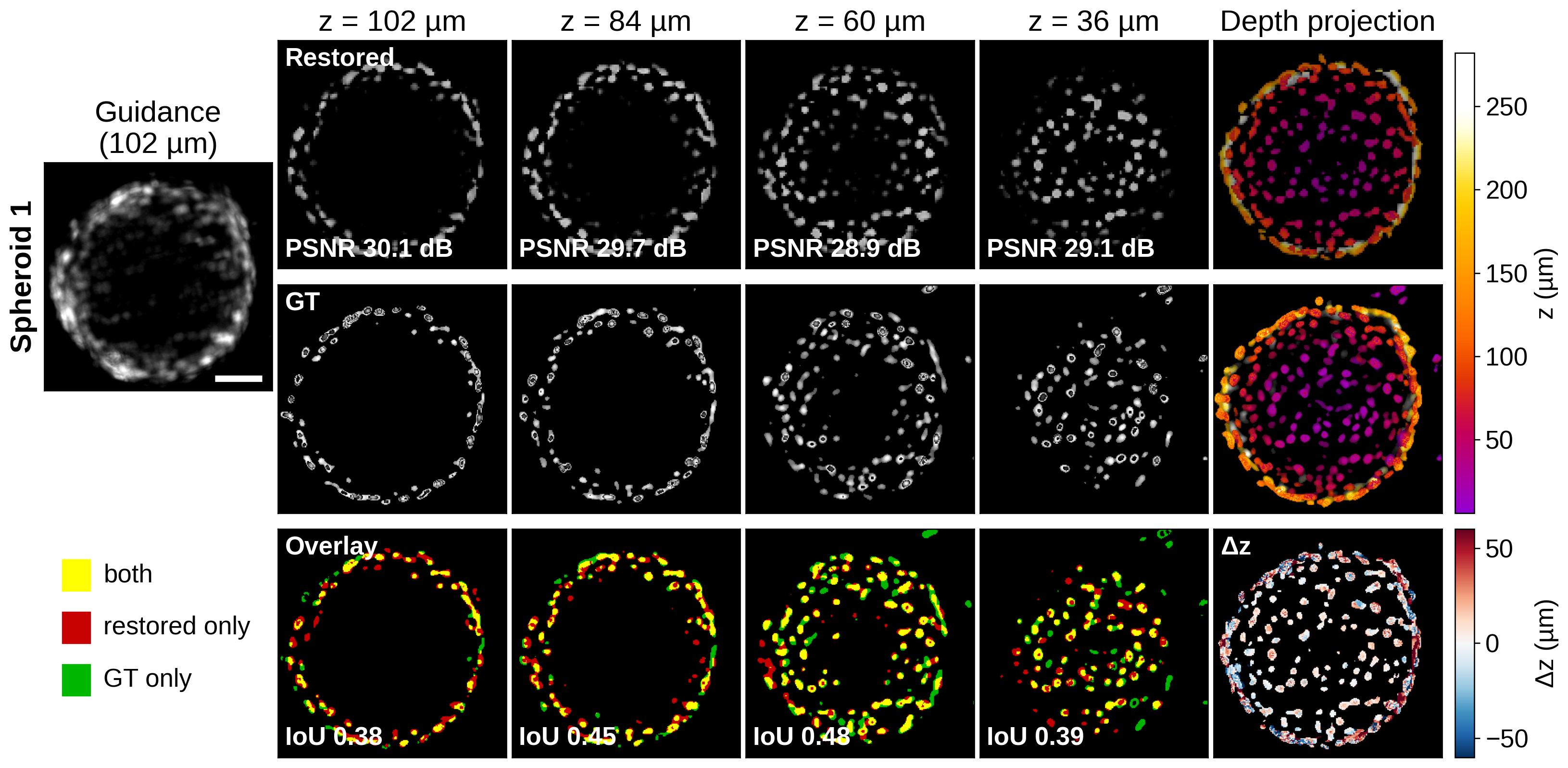}%
\caption{\textbf{Experimental spheroid reconstruction.} A held-out spheroid, reconstructed from a single experimental TP frame. Left: the guidance frame, at the plane selected by zSelect (\(102\,\mu\)m). Right: restored (top row) and reference (GT, middle row) planes at four heights; restored and GT planes share one display range. The PSNR of each restored plane is computed over the whole \(374\times374\,\mu\)m field. Bottom row: overlays of the binarized restored and GT planes (yellow: both; red: restored only; green: GT only; binarization as for the IoU, Methods, \S\ref{subsec:metrics}), with the IoU of each plane. Far right: depth projections of the restored and GT stacks, each pixel colored by the height of its brightest plane (color bar: height \(z\) in \(\mu\)m; first plane, which is not evaluated, excluded), and, below them, their height difference \(\Delta z\) (restored minus GT, \(\mu\)m; red: restored higher; blue: restored lower), shown only where both stacks contain structure (median \(|\Delta z|=12\,\mu\)m). Heights are sample depth above the glass (planes \(6\,\mu\)m apart, from \(4\,\mu\)m stage steps and the empirical axial factor of \(\approx1.5\); Methods, \S\ref{subsec:dataset}); all panels are cropped to \(292\,\mu\)m around the spheroid. Stack mean, PSNR/IoU: \(30.9\)\,dB/\(0.333\); test-set mean (20 spheroids), \(30.6\)\,dB/\(0.335\). Two more held-out spheroids: Supplementary Fig.~29. PSNR and IoU versus height and versus the distance from the guidance plane are in Supplementary Fig.~28. Scale bar: \(60\,\mu\)m.}
\label{fig:spheroids_compare}
\end{figure}

\subsection{Learning optimal optical encoding for snapshot 3D fluorescence microscopy}\label{sec:masklearning}
The large footprint of the fixed Tetrapod limits lateral resolution in dense specimens (\S\ref{subsec:main-results}). We therefore asked whether a phase mask designed jointly with the reconstruction network could perform better for snapshot 3D microscopy. To do so, we used the differentiable optical model to simulate the encoded guidance image from the experimental reference volumes at every step of the optimization, and backpropagated through it to enable mask learning during training (\S\ref{subsec:imaging-model}); the phase mask, reconstructor and zSelect are optimized together. For comparison, we used the same simulation and training framework, but this time with the experimentally retrieved TP mask (phase retrieved from calibration-bead measurements; Methods, \S\ref{subsec:dataset}) held fixed. This reference model simulates the same TP mask used in the experimental validation in the previous section, and is used as a reference to test whether the new learned optical encoding improves the reconstruction.

To learn optimal masks, we considered mitochondria, microtubules and spheroids, which differ in their three-dimensional organization. Mitochondria are comparatively fragmented and span a broader axial region, microtubules form a dense connected network, and spheroids have a more repetitive shell-like geometry. Different datasets yielded different optimal masks, as detailed in the next section. The dataset splits and acquisition parameters are given in Methods (\S\ref{subsec:dataset}), with quantitative structural characterization in Supplementary Fig.~5. Unless otherwise specified, the following cellular generalization tests use the masked intensity target introduced in \S\ref{subsec:platform} (formal definition in Methods, \S\ref{subsec:preprocessing}).

\subsubsection{Single-frame snapshot 3D reconstruction with a learned PSF design}

\begin{figure}[!htbp]
\centering
\makebox[\textwidth][c]{\includegraphics[width=12cm]{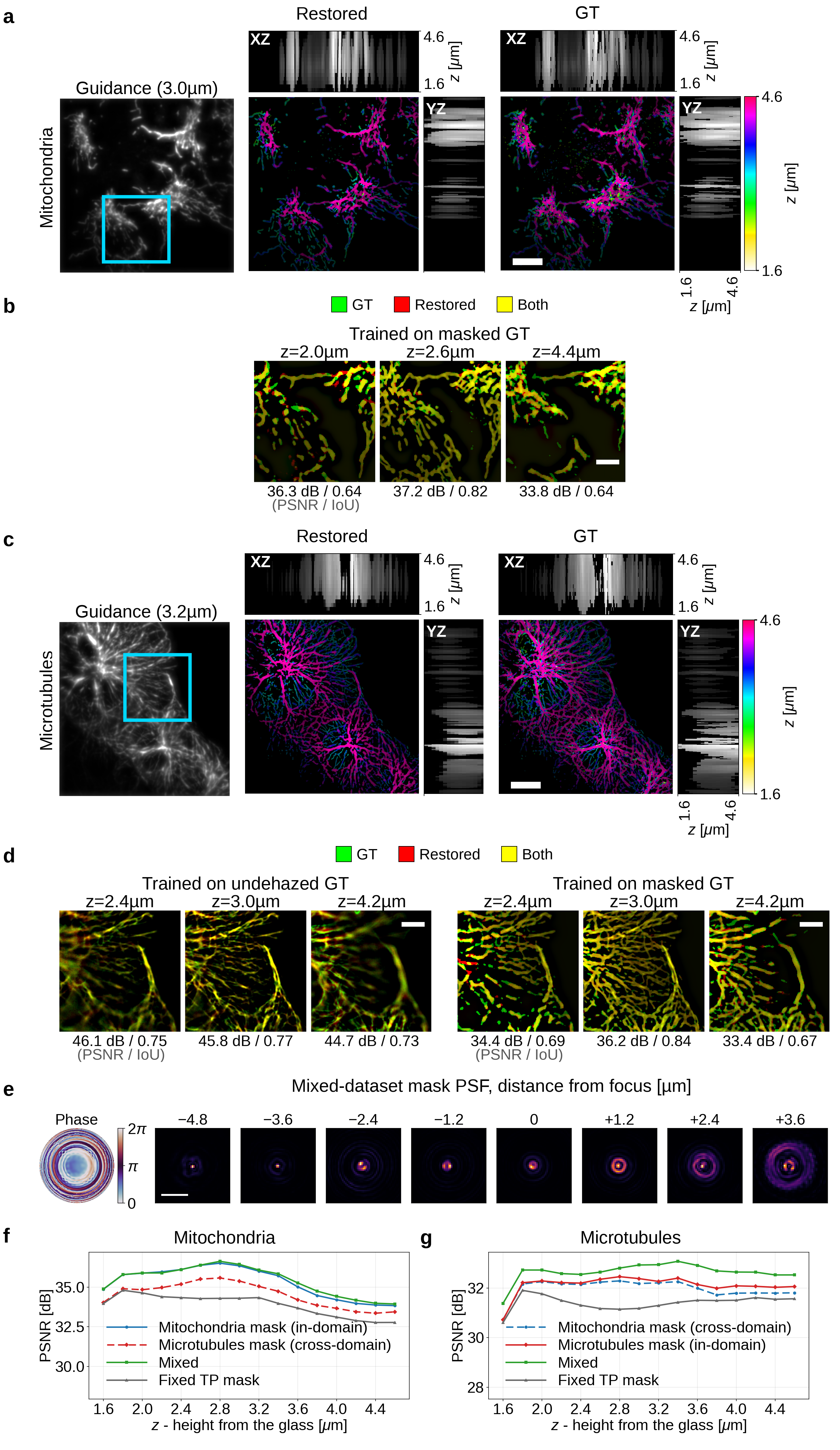}}%
\caption{\textbf{Simulated reconstructions with the mixed-dataset mask} (masked GT; one held-out field of view per structure). \textbf{a}, Mitochondria test set, the mixed-dataset mask (\S\ref{subsec:transfer}) with its jointly trained network: the simulated guidance frame at its zSelect plane, and the reconstructed and GT z-stacks, color-coded by height, with XZ and YZ views (scale bar: \(12\,\mu\)m). \textbf{b}, Reconstruction (red) and masked GT (green; yellow: both) at three heights in the region framed in cyan on the guidance frame in \textbf{a}, as unthresholded intensities (below each: whole-slice PSNR / IoU; scale bar: \(5\,\mu\)m). \textbf{c}, The same as \textbf{a} for the microtubule test set. \textbf{d}, Overlays as in \textbf{b} for the microtubule field, from the mixed model trained on the undehazed GT (left; reconstruction against the undehazed GT, Methods, \S\ref{subsec:dataset}) and from the masked-GT model of \textbf{c} (right). PSNR and IoU against the undehazed GT are not comparable with those against the masked GT. \textbf{e}, The mixed-dataset mask (wrapped phase) and its PSF from \(-4.8\) to \(+3.6\,\mu\)m from focus (\(0.4\,\mu\)m grid; each plane normalized to its peak; scale bar: \(2\,\mu\)m). \textbf{f},\textbf{g}, PSNR versus height \(z\) from the glass over the mitochondria (\textbf{f}; 502 stacks) and microtubule (\textbf{g}; 671 stacks) test sets for the mixed model (green), the two specialists (solid, in-domain; dashed, cross-domain) and the fixed TP mask (grey), all with masked GT. In-domain and cross-domain reconstructions of the same fields of view: Supplementary Figs.~11 and 12; IoU profiles: Supplementary Fig.~17; all masks and PSFs: Supplementary Fig.~14.}
\label{fig:sim_visual}
\end{figure}

A mask learned by joint optimization improves reconstruction, compared to the TP mask. On the mitochondria test set, PSNR increased from \(33.9\) to \(35.3\)\,dB and IoU from \(0.561\) to \(0.627\), and the learned mask was ahead at every height, by \(0.9\)--\(2.2\)\,dB (Fig.~\ref{fig:sim_visual}f, Supplementary Figs.~10 and 13).

The learned PSFs suggest how optical design addresses the tradeoff between the lateral resolution and depth encoding identified experimentally. Masks learned for mitochondria, microtubules and their combination converge to approximately concentric patterns that produce compact spots with rings that change with depth and differ above and below focus (Fig.~\ref{fig:sim_visual}e and Supplementary Figs.~11f and 12f; all masks and the fixed TP in Supplementary Fig.~14). The learned PSFs change more rapidly between neighbouring planes than the TP PSFs while occupying a smaller lateral footprint. This maintains axial discrimination over the cellular depth range while reducing the overlap caused by the broad TP pattern. Detailed PSF similarities, compactness measures and depth profiles are reported in Supplementary Table~7 and Fig.~15.

\subsubsection{Generalization -- transfer between structures and a shared optical design}\label{subsec:transfer}

We next asked how much the performance of the learned solution depends on a single specimen type, and whether genZ is capable of single-shot generalization, i.e.\ to perform a task on data it was never trained on, without fine-tuning or retraining, to a new specimen type. For this purpose, each specialist (a mask and a network trained on a single specimen type) was evaluated on the other structure's test set (Supplementary Figs.~11 and 12; PSNR profiles in Fig.~\ref{fig:sim_visual}f,g, IoU profiles in Supplementary Fig.~17). Remarkably, the mitochondria-trained system transferred zero-shot to microtubules with practically no loss relative to the microtubule specialist (IoU \(0.471\) versus \(0.489\)), which means that inference on microtubules is possible using the original mitochondria model, without any training of a microtubule model. Zero-shot transfer in the other direction produced a non-negligible yet small PSNR decrease (\(0.8\)\,dB) but retained good volumetric reconstruction. The depth profiles remained similar to those of the corresponding in-domain models (Fig.~\ref{fig:sim_visual}f,g), suggesting a change in reconstruction quality rather than failure at a particular depth. The complete metric comparisons are given in Supplementary Table~9, and the dependence on the distance from the guidance plane in Supplementary Fig.~18.

To further test whether one design could serve both structures, we trained a shared mask and network (the mixed-dataset model) on microtubules and two mitochondria datasets acquired months apart, retaining a separate zSelect plane for each structure (\S\ref{subsec:zselect}). Figure~\ref{fig:sim_visual} shows that the reconstructions follow the GT at the displayed heights for both structures (Fig.~\ref{fig:sim_visual}a--d). The shared model matched the mitochondria specialist and improved microtubule PSNR (Fig.~\ref{fig:sim_visual}f,g). Including the second mitochondria dataset also improved performance on additional held-out acquisition sessions (Supplementary Fig.~19). Thus, a common optical design and reconstructor can accommodate both structures, with the benefit of mixed training depending on the metric and test condition. Together, these results suggest that training genZ on a specific microscope and optical setup can generalize to more than the training sample type, and that generalization can further improve with added training data from either the training sample type or a different one.

\subsubsection{The interplay between prior structure knowledge and PSF depth encoding}\label{subsec:sph_masks}

A key question that comes up when using end-to-end learning is how much of the reconstruction is based on prior knowledge regarding the 3D structure of the sample, as opposed to relying on depth information encoded in the image by the learned PSF. This is similar to how 3D depth maps can be recovered by all-in-focus images in photography, given sufficient supervised training data that contains no optical depth cues \cite{bochkovskii2025depthpro,yang2024depthanythingv2,wang2025moge}. In this context, we regard the prior knowledge as the repetitive 3D structures in the dataset learned by the network. To explore this, we conducted several different tests, as detailed below.

In the cellular dataset experiments, we trained a mask for simply extending the depth of field, rather than encoding depth. This did not improve reconstruction compared to the learned mask. This suggests that the depth encoding capability of the learned PSF indeed provides meaningful information beyond the EDOF image and the structural prior (Supplementary Fig.~20).

Moreover, as additional validation that the learned depth encoding is meaningful---reversing, reshuffling or cyclically shifting the order of the simulated PSF planes at test time reduced reconstruction PSNR (by mapping structures to wrong heights), with smaller losses when shifts are small, also allowing for small focus shift robustness (Supplementary Table~8 and Fig.~16).

For further examination, we used the Spheroid dataset, because it presents a strong structural prior compared to the cellular datasets: spheroids have similar 3D shapes overall (spherical), and inter-sample homogeneity is relatively high. This suggests that 3D information would be implicitly contained in standard 2D projections, or equivalently, EDOF snapshots of spheroids.

We compared models trained with simulated phase masks (TP, EDOF) and several learned masks under different regularizations, and found that all masks achieved comparable restoration results, none outperforming the TP by much (Supplementary Note~10, Supplementary Fig.~31). This potentially suggests two things: (1) the structural prior in this dataset is a much stronger signal than the PSF-encoded image, as the choice of phase mask is near-negligible to achieving a good reconstruction, and (2) the TP mask is amongst the best solutions for this setting; during optimization we were unable to find a better depth-encoding mask than the TP for this task.

The spheroid dataset is also much smaller than the cell datasets, which has practical implications for data collection: the experimental spheroid model was trained on only 592 stacks, and reached useful reconstruction after approximately 17,000 steps, or \(5\)\,h on two A100 GPUs, whereas the cell models were trained for 210,000--265,000 steps (Supplementary Table~18). Spheroid models began to overfit early and required early stopping. A mitochondria model trained on a 592-stack subset of its training set, the size of the spheroid set, nearly matched the full model and did not overfit (Supplementary Note~9), so the early overfitting of the spheroid models appears to relate to their more repetitive structure rather than to dataset size alone, and a few hundred paired stacks sufficed for these tasks, suggesting a practical starting point for training genZ.

\subsection{Uncertainty estimation and visualization for reliable use}\label{subsec:uncertainty}
A reconstruction from one or two frames is an inference, not a measurement: like any learned reconstruction, genZ may add structure that is absent from the specimen or omit structure that is present \cite{bhadra2021hallucinations}, increasingly so away from the guidance plane, and a single output volume does not show where. We therefore attach calibrated per-voxel intervals to the output with conformalized quantile regression (CQR) \cite{romano2019conformalized}. A small network that reads the guidance frame(s), the reconstruction and the distance from the guidance plane predicts the lower and upper 5\% quantiles of the reconstruction error; one correction per voxel class (reconstructed structure, its rim, background), fitted on held-out acquisition sequences by conformal risk control \cite{angelopoulos2024conformal}, then shifts both bounds so that, in expectation, at most 10\% of the voxels of each class in a new volume lie outside their interval. A voxel whose interval reaches the segmentation threshold has an uncertain structure/background call. Combining these flags with those of a symmetric interval from a learned error scale, calibrated in the same way and more sensitive to missed structure, marks voxels as likely or possibly false or missing: on the experimental Dual test set, the intervals met the 90\% target in every class, and the \emph{likely} tier contained 77\% of false and 82\% of missed voxels while marking 23\% of correct structure and 6\% of correct background (Supplementary Note~11). We provide an interactive viewer that overlays these flags on the reconstruction for easy inspection (Supplementary Fig.~33). The intervals are computed at inference, with no need for a GT, but their 90\% coverage guarantee assumes data like the calibration stacks: on a separate imaging dataset coverage drops until the per-class corrections are recalibrated on 20 reference stacks, without retraining genZ; this is a short procedure for adapting the visualization tool to new data.

\section{Discussion}\label{sec:discussion}
In this work we explored the possibility to recover three-dimensional fluorescent volumes from one or two 2D images, i.e.\ snapshots, recorded using a standard microscope with a depth-encoding phase mask. While the application of such depth-encoding in the microscopic PSF has been used extensively in single emitter localization, e.g.\ in SMLM, it has been relatively unexplored for general fluorescence microscopy.

genZ shows that dense fluorescence volumes can be reconstructed from one or two snapshot channels when the network is trained on paired experimental measurements.

The following summarizes our key findings: A single standard frame gives the highest accuracy near its focal plane. Two standard frames are the strongest choice when their planes bracket the structures of interest, whereas a Dual mode, with one standard and one encoded frame at the same plane, sustains reconstruction farther from focus and suits specimens that extend axially relative to the native objective depth of field, such as the live mitochondria imaged here. All of these configurations use the same hardware and photon budget, so the choice can be made to suit each experiment.

genZ transfers well to new unseen sample types imaged on the same optical setup, as seen in simulation: learned masks transferred in a zero-shot manner between mitochondria and microtubules, and a shared mask--network pair matched the mitochondrial specialist and improved microtubule PSNR in these simulated tests. Adapting genZ to the Spheroid microscope required a new paired dataset and a training run of a few hours with the same procedure; together with the matched-size mitochondria control (Supplementary Note~9), this suggests that a few hundred paired stacks can be a practical starting point, provided that performance and training duration are checked on held-out specimens for each new task. The same differentiable framework can also design masks for other objectives, such as an EDOF with good peak intensity throughout the range (Supplementary Note~10).

Importantly, we added an uncertainty visualization tool, to enable reliable interpretation of the reconstructed z-stack. Exploring this tool, we have concluded that the highest uncertainty areas of the reconstruction are areas of dim intensities: on the experimental Dual mitochondria test set, the structure/background call was flagged as uncertain for \(90\%\) of the dimmest fifth of reconstructed-structure voxels, against \(35\%\) of the brightest fifth, and the intervals, although wider in absolute terms on bright structure, are several times wider relative to the local intensity on dim structure (Supplementary Note~11, Table~15). This suggests a direction for a reliability robustness improvement for future work, pushing the network to improve on those specific areas.

Several aspects remain unvalidated. The learned masks are a simulation study; fabricating them and evaluating reconstruction from their experimental measurements is the next step toward testing the complete optical-design framework. Generalization across substantially different numerical apertures or aberrations also remains to be established, for which compact mask placement directly behind the objective and models of field-dependent aberrations may help \cite{cohen2026plugandplay}. Focus robustness and alternative target-window definitions are examined in Supplementary Figs.~21--22 and Table~11. Finally, the volumetric video was reconstructed from a frame-by-frame time-lapse rather than at the maximum sustained hardware frame rate (limited by the samples' photobleaching), and direct throughput comparisons with light-field systems remain to be made \cite{wang2021vcdnet,wang2025slim,yi2023fvcd}.

Overall, genZ paves the way towards highly accessible snapshot 3D fluorescence microscopy, requiring only a minor modification to a microscope, in the form of a phase mask that can be fabricated and implemented in increasingly simple methods \cite{orangekedem2023nearindex,orangekedem2025lowres,leites2026dlp,cohen2026plugandplay}.

\backmatter

\section{Methods}\label{sec:methods}

\subsection{Using genZ on a new setup}\label{subsec:usage}
Applying genZ to a new microscope and sample type takes five steps; the rest of the Methods describes each of them for the setups used here.
\begin{enumerate}
\item \textbf{Optics.} A 4\(f\) relay with the phase mask in its Fourier plane is appended to the camera port of the wide-field microscope (Fig.~\ref{fig:overview}a). For two-frame configurations, a beam splitter sends the light to a second, unmodified camera (the optional standard channel). A z-stack of fluorescent beads through both paths registers the two cameras and retrieves the phase of the fabricated mask (\S\ref{subsec:dataset}, \S\ref{subsec:imaging-model}).
\item \textbf{Height reference.} All heights are measured from the lowest point of the lowest sample on the coverslip: \(z=0\) is the plane at which the lowest cells on the coverslip begin to appear in focus. Since the stage is slightly tilted, this plane is located at a few positions across the coverslip and a linear (planar) tilt is fitted to them, so that \(z=0\) follows the coverslip over the whole dish. Every acquisition, for training and at inference, is defined relative to this reference.
\item \textbf{Training data.} Paired z-stacks through both camera paths are acquired automatically over 100--260 fields of view per session (limited by file memory demands), starting at \(z=0\), with the automated scanning protocol described in \S\ref{subsec:acquisition}, and preprocessed into reconstruction targets (\S\ref{subsec:preprocessing}).
\item \textbf{Training.} genZ is trained jointly with zSelect (\S\ref{subsec:zselect}, \S\ref{subsec:restoration}). Besides the network weights, training returns the guidance plane, i.e.\ the height above the glass at which the snapshot is to be taken: one height for the single-frame configurations (1\(\times\)ST, 1\(\times\)TP) and for Dual, whose two cameras share one focal plane, and two heights for 2\(\times\)ST and 2\(\times\)TP; a model trained on several structures learns one such set per structure. The trained model is specific to its setup, acquisition configuration and specimen type; it is not a universal model.
\item \textbf{Snapshot imaging.} For a new sample, \(z=0\) and the tilt are found as in step 2, the focus is moved to the learned guidance height, and a single snapshot is acquired (for the Dual configuration, both cameras in the same exposure). One forward pass of the network reconstructs a 16-plane, \(3.2\,\mu\)m z-stack, centered on the specimen (\S\ref{subsec:preprocessing}); a focus error of \(\pm0.8\,\mu\)m costs at most \(1.2\)\,dB (Supplementary Fig.~22). For a video, each frame is reconstructed independently (\S\ref{subsec:video}). The 16-plane, \(3.2\,\mu\)m configuration and the image dimensions can be changed in the model settings according to the requirements of a new setup, but must then be changed consistently for the training data and for the later use of the trained model.
\end{enumerate}

\subsection{Dataset}\label{subsec:dataset}
\subsubsection{Sample preparation}
\paragraph{Fixed cells.} \(22\times22\)\,mm, \(170\,\mu\)m cover glasses (Deckgl\"aser, No.~1.5H) were cleaned in an ultrasonic bath with 5\% Contrad 70 (Decon) at \(60\,^\circ\)C for 30\,min, washed twice with double-distilled water (shaking for 10\,min each time), incubated shaking in absolute ethanol for 30\,min, sterilized with filtered 70\% ethanol for 30\,min and dried in a biological cabinet. U2OS cells (mitochondria datasets) or COS7 cells (microtubule dataset) at a concentration of 100,000--300,000 cells/ml in Dulbecco's Modified Eagle Medium (DMEM) with 1\,g/l D-glucose (Sartorius, 01-053-1A), supplemented with fetal bovine serum, penicillin--streptomycin and glutamine, were grown for 24\,h in a 6-well plate containing 6\,ml of the cell suspension and the cleaned cover glasses, at \(37\,^\circ\)C and 5\% CO\(_2\). The cells were fixed with 4\% paraformaldehyde and 0.2\% glutaraldehyde in PBS, pH 6.2, for 60\,min, washed and incubated in 0.3\,M glycine/PBS solution for 10\,min. The cover glasses were transferred into a clean 6-well plate and incubated in a blocking/permeabilization solution for 2\,h (10\% goat serum, 3\% BSA, 2.2\% glycine and 0.1\% Triton X-100 in PBS, filtered with a \(0.45\,\mu\)m Millex PVDF filter unit). The samples were then incubated with either 1:500 diluted rabbit anti-TOM20-AF647 antibody (Abcam, ab209606, lot 1010434-5) or rabbit anti-\(\alpha\)-tubulin-AF647 (Abcam, ab190573, lot 1081889-17) in the blocking/permeabilization buffer for 2\,h and washed five times with PBS, and then incubated with 1:500 diluted goat anti-rabbit-AF488 (Jackson ImmunoResearch, 111-545-144, lot 175500) in blocking/permeabilization solution for 2\,h and washed five times with PBS. For imaging, a PDMS chamber (\(22\times22\times3\)\,mm, with a \(13\times13\)\,mm hole cut in the middle) was positioned on the cover glass with the fixed cells to create a pool, to which Fluoromount-G medium (Invitrogen, 00-4958-02) was added, and a clean cover glass was placed on top to seal the sample.

\paragraph{Live cells.} U2OS cells were seeded in a black 24-well glass-bottom plate (Cellvis, P24-1.5H-N) at 180,000 cells per well and incubated at \(37\,^\circ\)C and 5\% CO\(_2\) for 24\,h. The wells were then washed with fresh medium, and 1\,ml of MitoTracker Deep Red FM (Invitrogen, M22426) diluted 1:40,000 in warm medium was added to each well. The plate was incubated at \(37\,^\circ\)C and 5\% CO\(_2\) for 30\,min, and the wells were washed three times with warm medium and imaged immediately.

\paragraph{Spheroids.} The multicellular spheroid dataset originates from Opatovski et al.~\cite{opatovski2024depthenhanced}, where the spheroid preparation is described.

The cell samples contain densely distributed subcellular structures (mitochondria, microtubules) typically spanning an axial range of \(\sim\!6\,\mu\mathrm{m}\) in the main cell datasets.

\subsubsection{Image acquisition}\label{subsec:acquisition}
The mitochondria and microtubule datasets were acquired on a Nikon Eclipse Ti2-E inverted fluorescence microscope equipped with a \(100{\times}\)/1.45\,NA oil-immersion objective. To demonstrate cross-platform robustness, we used the Spheroid dataset, which was acquired using a high-throughput IncuCyte S3 microscope equipped with a \(10{\times}\)/0.3\,NA air objective, with an effective magnification of \(5\times\) at the camera~\cite{opatovski2024depthenhanced,zoref2026spheroid}. The spheroid z-stacks were acquired with \(4\,\mu\)m stage steps over \(188\,\mu\)m of stage travel; owing to the refractive-index mismatch between the air objective and the spheroids in medium within round-bottom wells, each stage step corresponds to approximately \(6\,\mu\)m in the sample (\(282\,\mu\)m in total), using the empirical axial scaling factor of \(\approx1.5\) estimated for this imaging configuration by Zoref et al.\ (Supplementary Note~3 of ref.~\cite{zoref2026spheroid}), and all spheroid depths, in the text and figures, are given in sample units. Ground-truth volumetric data for the main cellular datasets were acquired with an Andor Sona sCMOS camera (11\,\(\mu\)m pixels) by mechanically scanning the objective through the desired axial range in \(0.2\,\mu\)m steps; at each focal position, a diffraction-limited fluorescence image was captured, yielding a 3D ground-truth z-stack. 

To acquire the paired PSF-encoded data on the primary setup, the microscope's light path was extended with a 4\(f\) relay directed at a second, Photometrics camera. A Tetrapod phase mask, fabricated to match the samples' axial range, was placed in the 4\(f\) Fourier plane, producing a PSF-encoded image on the second camera. The mask was fabricated by near-index-matched additive manufacturing \cite{orangekedem2023nearindex} and was placed on a 3D-printed holder in the 4\(f\) system \cite{cohen2026terrace}. The two camera paths were manually aligned to a common focal plane and subsequently co-registered using calibration beads (\S\ref{subsec:preprocessing}); the same bead measurements were used to retrieve the phase of the fabricated mask for use in the differentiable forward model (\S\ref{subsec:imaging-model}).

An automated XY,Z scanning protocol was used to acquire a large-scale paired dataset. In each imaging session, 100--260 non-overlapping fields of view were imaged via automated stage motion; the automated protocol can collect thousands of fields of view per day. Each field of view was first z-scanned through the PSF-encoded path, which has lower SNR than the conventional path and was therefore imaged first while sample fluorescence was least depleted, and then through the conventional path to acquire the corresponding ground-truth stack. The final cellular datasets consist of 4,969 mitochondria z-stacks and 3,326 microtubule z-stacks (2,655 training and 671 test). The mitochondria z-stacks come from two datasets and two held-out sessions: the first dataset (2,117 training and 502 test stacks) is used throughout this work; the second, acquired several months earlier with the same sample preparation, setup and protocol (998 training and 251 test stacks), is used in the mask-learning experiments (\S\ref{sec:masklearning}); and two further sessions from the same period as the second dataset (1,101 stacks, acquired on 4 and 12 August 2025) were never used for training and serve as a held-out test set, of which the 550 stacks of their test split were evaluated (Supplementary Note~3). The second dataset and the held-out sessions also include a second PSF-encoded channel, imaged through a TP mask, which is not used in this work but is included in the published dataset. The 612 spheroid z-stacks (592 training and 20 test) come from Opatovski et al.~\cite{opatovski2024depthenhanced} and were preprocessed with the same pipeline. The train/test partitioning and exclusions are given in the Supplementary Methods (Supplementary Table~3).

\subsubsection{Data preprocessing}\label{subsec:preprocessing}
Raw fluorescence image stacks were processed with an automated pipeline prior to network training, designed to extract the informative axial region of each acquisition while reducing background fluorescence and out-of-focus haze.

To correct minor optical misalignment between the two camera paths, images from the ground-truth channel were rotated by \(5^\circ\), isotropically scaled by a factor of 1.031, and center-cropped from \(1400\times1400\) to \(1200\times1200\) pixels. During training, images were further cropped to \(640\times640\) pixels, yielding an effective field of view of approximately 68--70\,\(\mu\)m in the sample plane (at \(\sim\!0.11\,\mu\text{m/px}\)). The spheroid acquisitions have 60 slices at \(320\times320\) pixels, trimmed to the 48 planes shared by the TP and ST channels.

For each acquired stack, the axial slice with the highest image sharpness was identified automatically using the standard deviation of a \(3\times3\) Laplacian-filtered image as a focus metric. A 32-plane crop supplies the forward model, while the 16-plane window centered on the sharpest slice defines the reconstruction target. The wider input crop accounts for light contributions from outside the target window. The output planes are therefore indexed relative to this specimen-centered window rather than to the absolute height above the glass; the window's position is known for every training and test stack, which places the evaluation on the common height axis, but it is not predicted at inference.

Two processed versions of each standard (ST) stack are used. The \emph{dehazed} stack is obtained by rolling-ball background subtraction (radius 5 pixels) followed by median filtering (radius 2 pixels), which suppresses haze from out-of-focus neighbouring planes; it is the object volume from which encoded measurements are simulated (\S\ref{subsec:imaging-model}). The reconstruction target, the \emph{masked GT}, keeps the measured ST intensities inside a foreground mask derived from the dehazed stack. For each training or test crop, a single Triangle threshold \(T\) is computed from the 256-bin intensity histogram of the whole 32-plane dehazed crop \(D\), and the masked GT of the undehazed crop \(S\) is
\[
X(x,y,z) = S(x,y,z)\,\mathds{1}\!\left[D(x,y,z) > T\right],
\]
without morphological operations. The masked GT therefore retains the measured, unfiltered intensities of the in-focus structure while removing background and diffuse out-of-focus light, including dim signal below the threshold; it is a processed ST reference rather than independent optical ground truth. Its 16-plane window is the supervision target and the evaluation reference, and its full 32-plane stack is the object of the convolution-domain consistency regularizer (\S\ref{subsec:convreg}). For the spheroids, the target is the dehazed stack. Every volume (target window, simulator input and guidance stack) is normalized independently as \(\tilde{x} = 2(x-\mu)/\sigma - 1\), with \(\mu\) and \(\sigma\) its mean and standard deviation.

\subsection{Differentiable imaging forward model}\label{subsec:imaging-model}
To simulate phase-encoded volumetric measurements during training, and to provide the gradient path needed for the mask-learning study in \S\ref{sec:masklearning}, we implemented a differentiable forward imaging model with two stages: a scalar wave-optics model that generates depth-dependent point spread functions (PSFs) from a phase mask, and a differentiable image-formation model that renders a 2D encoded measurement from a ground-truth volume. Both stages are differentiable and implemented in PyTorch. 

\subsubsection{Phase-mask optical model}
The optical encoder is a phase mask in the back focal plane of the 4\(f\) system, parameterized as a real-valued tensor \(\phi(u,v)\) restricted to a circular support matching the mask's physical aperture; gradients outside this support are suppressed during optimization so that only physically realizable mask pixels are updated. For axial position \(z\), the complex field at the back focal plane is
\[
E_{\mathrm{BFP}}(u,v;z) = C(u,v)\exp\!\left[i\left(\Phi_z(u,v) + \phi(u,v)\right)\right],
\]
where \(C(u,v)\) is the effective pupil support after enforcing the objective numerical aperture and the sample-medium angular support, and \(\Phi_z(u,v) = k_s\cos\theta_s(u,v)\,z + k_i\cos\theta_i(u,v)\,z_{\mathrm{NFP}}\) is the axial propagation phase, with \(k_s = 2\pi n_s/\lambda\), \(k_i = 2\pi n_i/\lambda\), and \(n_s\), \(n_i\) the refractive indices of the sample and immersion media. The depth-dependent coherent field at the image plane follows by Fourier propagation, \(U_z(x,y) = \mathcal{F}\{E_{\mathrm{BFP}}(u,v;z)\}\), and the incoherent PSF is \(h_z(x,y) = |U_z(x,y)|^2\), convolved with a small Gaussian kernel to account for finite sampling and residual blur, then photon-normalized. The resulting PSF stack contains 25 axial planes of size \(51\times51\) pixels, assuming an axial spacing of \(0.4\,\mu\text{m}\) for the main datasets (this, as well as the system's optical parameters, can be changed for any new experiment). For the spheroids, the PSF is rendered with one plane per \(4\,\mu\)m stage step. With the air objective focusing into spheroids in medium (\(n\approx1.34\)) within round-bottom wells, a stage step \(\Delta\) moves the focal plane by approximately \(1.5\,\Delta\) in the sample, an empirical factor that also reflects the well geometry (\S\ref{subsec:dataset}; ref.~\cite{zoref2026spheroid}), so consecutive spheroid planes are \(6\,\mu\)m apart in the sample, and the PSF planes are simulated at these sample depths (47 planes, \(\pm138\,\mu\)m). All spheroid depths are therefore given in sample depth (\(6\,\mu\)m per plane, \(282\,\mu\)m over the 48-plane stack, with \(z=0\) at the first plane of the reconstructed stack). Model parameters used in training were \(M=100\), \(\mathrm{NA}=1.45\), \(n_i=1.518\), \(n_s=1.33\), \(\lambda=0.550\,\mu\mathrm{m}\), and a 4\(f\) focal length of \(200{,}000\,\mu\mathrm{m}\) for the cellular datasets; the spheroid model uses the effective magnification \(M=5\), \(\mathrm{NA}=0.3\), an air objective, \(\lambda=0.509\,\mu\mathrm{m}\) and a 4\(f\) focal length of \(100{,}000\,\mu\mathrm{m}\) (\S\ref{subsec:dataset}).

\subsubsection{Differentiable image formation}
Given a dehazed ground-truth volume \(X = \{X_c\}_{c=1}^{C}\), a simulated encoded frame at guidance plane \(m\) is
\[
Y_m(x,y) = \sum_{c=1}^{C} X_c(x,y) * h_{m-c}(x,y),
\]
where \(*\) is 2D convolution and \(h_{m-c}\) is the PSF slice whose axial offset matches the distance between object slice \(c\) and plane \(m\); boundary slices are handled by zero-padding along the axial dimension. This convolution is computed in the frequency domain, with the ground-truth stack padded and an FFT-based 3D convolution kernel constructed so that the PSF stack's center aligns with the desired guidance plane. A global affine calibration, \(Y_{\mathrm{cal}} = \alpha Y + \beta\) with \(\alpha = 2.0114\) and \(\beta = 0.7997\), the means of per-stack least-squares fits of simulated to experimental TP stacks, is applied after convolution (Supplementary Methods).

\subsubsection{Learned axial-plane selection (zSelect)}\label{subsec:zselect}
zSelect is a Gumbel-Softmax-relaxed selection module \cite{jang2017gumbel,maddison2017concrete}, following the differentiable-subsampling approach previously used for MRI and ultrasound acquisition design \cite{huijben2020dps,huijben2020mri,huijben2020ultrasound}, that learns which axial plane of the guidance stack (acquired or simulated; one plane, or two for two-frame configurations) is most informative as the guidance frame. The candidates are the 32 planes of the acquired stack for experimental guidance and the central 16 planes (planes 8--23) for simulated guidance. During training, the straight-through Gumbel-Softmax temperature \(\tau\) is annealed exponentially from \(\tau=30\) by a factor of \(0.9999\) per training iteration to a floor of \(10^{-4}\), reached after about \(126{,}000\) iterations (Supplementary Methods). During inference evaluation, the plane is picked deterministically via \(\arg\max\). When a single model is trained on several structures, a separate set of zSelect logits is learned per structure, so that each structure is guided by its own plane. The implementation details and the learned planes of all models are given in the Supplementary Methods (Supplementary Table~4).

\subsection{Reconstruction model}\label{subsec:restoration}
\subsubsection{Network architecture}
The reconstruction network is a hierarchical, multi-scale transformer derived from the Hourglass Diffusion Transformer (H-DiT) architecture \cite{crowson2024hourglass}. Rather than performing iterative diffusion sampling, the network is trained to directly regress a point estimate of the underlying volume, conditioned on the encoded measurement, under a supervised per-voxel reconstruction loss. The \(640\times640\) input images are patchified at \(4\times4\), resulting in \(160\times160\) tokens at the highest resolution level (Supplementary Fig.~1); the models trained with the dehazed GT (Supplementary Information) use \(8\times8\) patches, and the spheroid models (\(320\times320\) inputs) use \(2\times2\) patches. The four levels have widths of 192, 384, 768 and 1024 channels with 2, 2, 4 and 8 transformer blocks; the first level uses shifted-window self-attention (\(8\times8\) windows) and the deeper levels global self-attention. The network is conditioned on the selected guidance plane index via a mapping MLP (width 256, depth 2). The full model, including the phase mask and zSelect logits, contains approximately 199.3 million parameters.

\subsubsection{Loss formulation and network training}
The network is optimized using a Mean Absolute Error (MAE / L1) reconstruction loss between the predicted volume \(\hat{x}\) and the target \(x\). When mask learning is enabled (\S\ref{sec:masklearning}), we additionally apply a depth-discrimination regularizer \(\mathcal{L}_{\text{disc}}\) to the phase mask \(\phi\) to penalize point spread functions at different depths from looking too similar:
\[
\mathcal{L}_{\text{disc}} = \operatorname{mean}_{m \neq n}\max(0, \langle \hat{p}_m, \hat{p}_n \rangle - \mu)
\]
where \(\hat{p}_m = p_m / \|p_m\|\) are the normalized PSFs across depths, \(\mu = 0.5\) is the margin, and the loss is weighted by \(\lambda_{\text{disc}} = 0.05\). The total loss is thus \(\mathcal{L} = \text{MAE}(x, \hat{x}) + \lambda_{\text{disc}}\mathcal{L}_{\text{disc}}(\phi)\). For the spheroid masks, we also constrain the PSF energy. The simulated PSF planes are cropped to \(51\times51\) pixels and normalized to unit energy, so light that the mask directs outside the crop would otherwise be lost without cost. With \(\eta_z\) the share of plane \(z\)'s energy inside the crop, we add
\[
\mathcal{L}_{\text{energy}} = \operatorname{mean}_{z}\max\!\left(0,\, \log\eta_{\min} - \log\eta_z\right),
\]
with \(\eta_{\min} = 0.9\) and a weight of \(0.1\) (\S\ref{sec:masklearning}). 

Model parameters were optimized with AdamW using a constant learning rate of \(5 \times 10^{-4}\) (no warmup, no weight decay), \(\beta = (0.9, 0.99)\), and a global batch size of 32 via gradient accumulation on two GPUs. Model weights were tracked with an exponential moving average (EMA) with a decay of 0.999 per training iteration. Training iterations are counted in mini-batches; the configuration of every model is listed in Supplementary Table~2.

\subsubsection{Convolution-domain consistency regularizer}\label{subsec:convreg}
When training with experimental TP guidance, the acquired TP z-stack \(T = \{T_z\}\) provides an additional, physically grounded constraint on the reconstruction: re-imaging a correct reconstruction through the TP optics should reproduce the acquired measurement. We therefore re-image the reconstructed volume \(\hat{x}\) with a separate, frozen copy of the differentiable forward model (\S\ref{subsec:imaging-model}), using the experimentally retrieved phase of the fabricated TP mask on the \(0.2\,\mu\)m acquisition grid. Before re-imaging, the reconstructed 16-slice window is padded back to the full depth of the acquired stack with the GT's own slices outside the window, so that out-of-window light is accounted for. A global affine calibration, \(\alpha\,Y + \beta\), is fitted by least squares between the forward model applied to the GT and the acquired TP stack at the start of training. For every plane \(z\) of the reconstructed window, we compute the MAE between the simulated and acquired TP frames, both for the reconstruction, \(L_{\hat{x}}(z)\), and for the GT, \(L_{x}(z)\). As the forward model does not reproduce the experimental measurement perfectly, even the GT does not explain it exactly (\(L_x(z) > 0\)); we therefore penalize the reconstruction only where it explains the measurement worse than the GT does, using a hinge formulation:
\[
\mathcal{L}_{\text{conv}} = \operatorname{mean}_{z}\max\!\left(0,\, L_{\hat{x}}(z) - L_{x}(z)\right).
\]
This reduces pressure on the network to absorb the forward model's mismatch into the reconstruction. The regularizer is added to the reconstruction loss with a weight of \(1.0\), linearly ramped up over the first \(10{,}000\) training steps. It is applied at training time only, and does not change the network or its inference.

\subsubsection{Evaluation metrics}\label{subsec:metrics}
Reconstruction fidelity was assessed per slice of the reconstructed window on the normalized data. Peak signal-to-noise ratio (PSNR) uses a fixed data range \(R=60\) and the mean squared error pooled over the test stacks at each slice. The structural similarity index (SSIM) uses an \(11\times11\) Gaussian window (\(\sigma=1.5\)) on data shifted by \(+1.1\) and clipped to \([0, 2.2]\). Intersection over union (IoU) is computed after binarizing the prediction and the reference independently in each slice: with a Triangle threshold for mitochondria and microtubules, and with an IsoData threshold after rolling-ball and median filtering for spheroids. Means over heights average the per-plane values over \(1.6\)--\(4.6\,\mu\)m; the full conventions are given in the Supplementary Methods.

\subsubsection{Inference}
At inference, the frame or frames of the model's acquisition configuration (\S\ref{subsec:usage}), acquired at its learned guidance plane or planes, are normalized as in training (\S\ref{subsec:preprocessing}) using only the acquired snapshots: a single snapshot is normalized on its own, and for time-lapse data each frame is dehazed in 2D and the foreground threshold and normalization statistics are computed over all frames of the clip. One forward pass of the network then predicts the reconstructed volume, whose planes are indexed relative to the specimen-centered target window (\S\ref{subsec:preprocessing}). No reference stack or additional calibration is needed for each reconstruction once the setup calibration is established. Video frames are reconstructed independently (\S\ref{subsec:video}).

\bmhead{Funding}
This research was supported by the ISRAEL SCIENCE FOUNDATION (grant No. 1081/24).

\bmhead{Acknowledgements}
We thank Roy Mitrany, Hovav Gazit and Professor Mark Silberstein for their generous help with compute resources.

\bibliography{sn-bibliography}%

\end{document}